\documentclass[10pt,letterpaper]{article}
\usepackage[margin=1in]{geometry}
\usepackage[T1]{fontenc}
\usepackage[utf8]{inputenc}
\usepackage{lmodern}
\usepackage{microtype}
\usepackage{amsmath,amssymb}
\usepackage{booktabs}
\usepackage{longtable}
\usepackage{tabularx}
\usepackage{multirow}
\usepackage{graphicx}
\usepackage{xcolor}
\usepackage{listings}
\usepackage[numbers,sort&compress]{natbib}
\usepackage[hidelinks]{hyperref}
\usepackage[capitalise,noabbrev]{cleveref}
\usepackage{xspace}
\usepackage{tikz}
\usetikzlibrary{positioning,arrows.meta,fit,calc}
\usepackage{tcolorbox}
\xspaceaddexceptions{\%}
\newcommand{\authorplaceholder}{Yasir Mahmud}

\newcommand{\repourl}{\url{https://github.com/yasirmahmud/lean-hw-trust}}
\newcommand{\lean}[1]{\texttt{#1}}
\newcommand{\nd}{\lean{native\_decide}\xspace}
\newcommand{\bvd}{\lean{bv\_decide}\xspace}

\newcommand{\sorry}{\lean{sorry}\xspace}
\newcommand{\pa}{\lean{\#print axioms}\xspace}

\newcommand{\aokiBigCert}{\lean{bp-os-cl} and \lean{sp-ba-cl}\xspace}
\newcommand{\aokiBigCertLE}{1.8--2.3\xspace}
\newcommand{\aokiBigCertRatio}{9--16\xspace}
\newcommand{\aokiChkOverGen}{14\xspace}

\newcommand{\aokiChkRatio}{22\xspace}

\newcommand{\aokiLeanOverExt}{12.3\xspace}

\newcommand{\aokiSizeRatioTypical}{1.1--2.4\xspace}
\newcommand{\aokiSizeRatioTypicalN}{14\xspace}

\newcommand{\baseLnxSeven}{3.5\xspace}
\newcommand{\baseLnxTen}{7.3\xspace}
\newcommand{\epflExtOverRaw}{1.50\xspace}

\newcommand{\epflLargestCake}{1{,}090\xspace}
\newcommand{\epflLargestCakeRSS}{4.0\xspace}
\newcommand{\epflLargestDesign}{square\xspace}

\newcommand{\epflLargestLean}{2{,}272\xspace}

\newcommand{\epflLargestLeanRSS}{94\xspace}

\newcommand{\epflLargestProof}{16.6\xspace}
\newcommand{\epflLeanOverCake}{2.5\xspace}

\newcommand{\epflLeanOverExt}{1.49\xspace}

\newcommand{\epflUnsolvedAbc}{2--29\xspace}

\newcommand{\nAudited}{28{,}032\xspace}

\newcommand{\nBvd}{421\xspace}
\newcommand{\nCrossChecks}{1{,}127\xspace}
\newcommand{\nCustom}{20\xspace}
\newcommand{\nEpflCertified}{15\xspace}

\newcommand{\nEpflUnsolved}{5\xspace}

\newcommand{\nGenerated}{13{,}738\xspace}

\newcommand{\nMismatch}{0\xspace}
\newcommand{\nNative}{1{,}303\xspace}

\newcommand{\nReplayModules}{1{,}158\xspace}
\newcommand{\nReplayTheorems}{14{,}294\xspace}

\newcommand{\nSorry}{174\xspace}
\newcommand{\nTaxFront}{8\xspace}
\newcommand{\nTaxFrontLLM}{4\xspace}
\newcommand{\nTaxKernel}{20\xspace}
\newcommand{\nTaxKernelLLM}{4\xspace}
\newcommand{\nTaxLLM}{8\xspace}
\newcommand{\nTaxRepoOnly}{10\xspace}
\newcommand{\nTaxonomy}{32\xspace}

\newcommand{\nUser}{14{,}294\xspace}
\newcommand{\pctKernel}{86.6\xspace}

\newcommand{\sweepAlgMaxWidth}{64\xspace}

\newcommand{\sweepAlgTopLean}{14.4\xspace}

\newcommand{\sweepCecFirstTO}{12\xspace}
\newcommand{\sweepCecMaxWidth}{10\xspace}

\newcommand{\varCVmax}{16\xspace}
\newcommand{\varCVmedian}{2.5\xspace}

\newtcolorbox{answer}[1]{colback=gray!5,colframe=gray!45,boxrule=0.5pt,arc=1.5pt,left=5pt,right=5pt,top=3pt,bottom=3pt,
  fontupper=\small,fonttitle=\small\bfseries,coltitle=black,colbacktitle=gray!15,title={#1}}

\title{How Much Can You Trust a Lean 4 Hardware Proof?\\
\large Trust Boundaries, Ecosystem Audit, and Certificate-Checking Costs}
\author{\authorplaceholder}
\date{}

\begin{document}
\maketitle
\begin{abstract}
Lean~4 is increasingly used to verify hardware, and a successful build is often taken as evidence that a design is correct.
However, the Lean kernel guarantees only that each proof establishes its stated theorem. It does not show whether the proof rests on unproved axioms or on compiled code the kernel never inspects, nor whether the theorem concerns the hardware artifact or only a Lean model of it.
We make both gaps explicit with the Lean Proof Trust Profile, which records how a result was checked and how far it reaches toward the artifact. We survey the \nTaxonomy Lean~4 hardware works and audit twelve public projects, replaying all \nUser counted theorems through the kernel.
Most theorems (\pctKernel\%) are checked by the kernel alone, and most of the rest rely on documented native evaluation, but we also find a generated assertion advertised as proved that is in fact admitted, an inconsistent axiom, and continuous integration that checks an empty file.
No audited project's headline result is both kernel-checked and about the hardware artifact itself.
To measure what reaching the artifact costs, we check SAT and algebraic certificates inside Lean.
Compared with an external verified checker, this costs about $1.5\times$ for equivalence checking and $12\times$ for 64-bit multipliers, mainly because Lean checks certificates more slowly, yet each design takes only seconds to minutes; every instance we could not certify failed in the solver or because of circuit structure.
We release our audit tool, data, reporting guidelines, and a living registry of the surveyed works.

\end{abstract}

\section{Introduction}\label{sec:intro}

Lean~4~\citep{moura2021lean} has quickly become a platform for hardware verification. In three years it has been used for hardware description languages, verified hardware compilers, instruction-set models, cache coherence, multiplier certificates and masking countermeasures (\cref{sec:landscape}), and a growing share of this work is produced with LLM agents. Results are summarized as ``verified in Lean'' or ``proved in Lean''.

The phrase suggests a uniform guarantee: a small kernel has checked the proof, so the hardware is correct. This intuition is incomplete in two ways.
First, not everything that builds is checked. \sorry is a warning rather than an error, so an unfinished proof builds and passes CI. Any user can declare an axiom. \nd and \bvd discharge goals by running compiled code, and an option can switch kernel checking off.
Second, a kernel-checked theorem is about a Lean \emph{model}. Whether it says anything about a Verilog file, a netlist or a chip depends on the translators between the two, which are usually unverified.
Lean's \pa command exposes part of the first gap, one theorem at a time. Nothing exposes the second.

This paper measures both gaps on real projects. We ask three research questions.
\begin{description}
\item[RQ1: Is what the projects claim actually checked?] We compute what every theorem of twelve public Lean~4 hardware projects rests on, and look for what this computation cannot see.
\item[RQ2: What are the checked theorems about?] We trace how each project connects its theorems to hardware, and test whether its headline theorems say something non-trivial.
\item[RQ3: What does it cost to reach the artifact?] A few works state theorems about the circuit file itself, by checking solver certificates inside Lean. We measure the price of that guarantee against uncertified tools and external certificate checkers.
\end{description}

\paragraph{Findings.}
Most theorems are sound in the strict sense: \pctKernel\% of the \nUser counted theorems in built modules depend only on the kernel and the standard axioms, and every project builds. The exceptions, however, are invisible to a green build. An HDL macro emits every assertion theorem as \sorry while its example says the assertions are proved automatically. A test axiom is inconsistent and proves \lean{False}. A CI step compiles an empty file instead of the tests it names (RQ1).
More fundamentally, no audited project's headline claim is both kernel-only and about the hardware artifact. The HDLs prove properties of Lean designs and emit Verilog through unverified printers; the projects that import Verilog, Sail or MLIR do so through unverified translators (RQ2).
For the combinational tasks we studied, certificate checking inside Lean is affordable. On the same inputs, the certified flow with the check in Lean costs about $1.5\times$ the flow with an external verified checker for equivalence checking, and about $12\times$ for 64-bit multipliers, which take seconds to minutes each. What limits these flows is mostly whether the solver finishes and whether the netlist has the structure that algebraic methods need (RQ3).

\paragraph{Contributions.}
\begin{itemize}
\item The Lean Proof Trust Profile (C/B) and a registry of Lean~4 hardware works by layer and trust surface, \nTaxonomy as of 7 December 2026 and maintained as new work appears (\cref{sec:levels,sec:landscape}).
\item A trust audit of twelve projects that goes beyond \pa: theorem-level axiom closures, source scans for what closures miss, model connections and vacuity checks (\cref{sec:rq1,sec:rq2}).
\item A comparison of uncertified, externally checked and in-Lean flows on EPFL equivalence checks and AOKI multipliers, complementing PacSat's Lean timings on all 192 AOKI designs with external-flow comparisons on 16 of them and a width sweep, to study width and netlist structure (\cref{sec:rq3}).
\item A checklist and copyable Trust Statement for authors and reviewers, and \lean{lean-trust-audit}, a tool with CI support that runs our audit on any built Lake project (\cref{sec:recommendations}).
\end{itemize}

Our findings are not accusations. Most concern infrastructure such as macros, tests and CI rather than the central theorems of papers, several are documented by the projects themselves, and the maintainers were informed before publication. Their point is that ``verified in Lean'' needs a qualifier, and that providing one is cheap.

\section{What a Lean Hardware Proof Rests On}\label{sec:background}

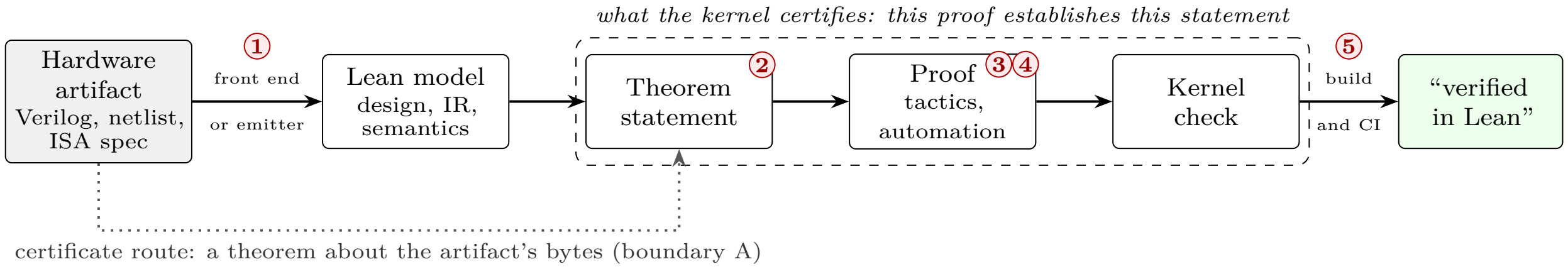
\begin{figure*}[t]
\centering
\resizebox{\linewidth}{!}{
\begin{tikzpicture}[
    font=\footnotesize,
    box/.style={draw, rounded corners=2pt, align=center, minimum height=1.05cm, text width=1.85cm, fill=white},
    hw/.style={box, fill=gray!12},
    arr/.style={-{Stealth[length=2mm]}, thick},
    pt/.style={circle, draw=red!70!black, fill=red!8, text=red!60!black, inner sep=0.6pt, font=\scriptsize\bfseries},
    node distance=0.85cm]
  \node[hw]  (art)  {Hardware artifact\\[-1pt]{\scriptsize Verilog, netlist,}\\[-2pt]{\scriptsize ISA spec}};
  \node[box, right=1.45cm of art] (model) {Lean model\\[-1pt]{\scriptsize design, IR,}\\[-2pt]{\scriptsize semantics}};
  \node[box, right=of model] (stmt)  {Theorem\\statement};
  \node[box, right=of stmt]  (proof) {Proof\\[-1pt]{\scriptsize tactics, automation}};
  \node[box, right=of proof] (kern)  {Kernel\\check};
  \node[box, right=1.1cm of kern, text width=1.6cm, fill=green!8] (ok) {``verified\\in Lean''};
  \draw[arr] (art) -- node[above=2pt, font=\tiny]{front end} node[below=2pt, font=\tiny]{or emitter} (model);
  \draw[arr] (model) -- (stmt);
  \draw[arr] (stmt)  -- (proof);
  \draw[arr] (proof) -- (kern);
  \draw[arr] (kern)  -- node[above=2pt, font=\tiny]{build} node[below=2pt, font=\tiny]{and CI} (ok);
  \node[draw, dashed, rounded corners=4pt, inner sep=5pt, fit=(stmt)(proof)(kern), inner xsep=3pt,
        label={[font=\scriptsize\itshape]above:what the kernel certifies: this proof establishes this statement}] (kbox) {};
  \draw[arr, dotted, gray!70!black] (art.south) |- ++(0,-0.75) -| node[pos=0.25, below, font=\scriptsize, text=gray!40!black]
       {certificate route: a theorem about the artifact's bytes (boundary A)} (stmt.south);
  \node[pt] at ($(art.east)!0.5!(model.west)+(0,0.62)$) {1};
  \node[pt] at ($(stmt.north east)+(-0.12,-0.12)$) {2};
  \node[pt] at ($(proof.north east)+(-0.42,-0.12)$) {3};
  \node[pt] at ($(proof.north east)+(-0.12,-0.12)$) {4};
  \node[pt] at ($(kern.east)!0.5!(ok.west)+(0,0.62)$) {5};
\end{tikzpicture}}
\caption{From hardware to ``verified''. The kernel checks only that a proof establishes a statement about a Lean model. Trust can widen at five points: \textcircled{\scriptsize 1}~the translator or emitter between the hardware artifact and the model; \textcircled{\scriptsize 2}~a statement that says less than its name suggests; \textcircled{\scriptsize 3}~proofs that use \sorry or user axioms; \textcircled{\scriptsize 4}~proofs that run compiled code instead of being checked; \textcircled{\scriptsize 5}~a build that does not check the module at all, or a kernel check that has been switched off.}
\label{fig:pipeline}
\end{figure*}

\Cref{fig:pipeline} shows how a hardware result reaches the status ``verified in Lean'', and where trust can widen along the way.

\paragraph{The kernel.}
Lean~4 elaborates tactics, macros and notation into terms of a dependent type theory, and a small \emph{kernel} type-checks every declaration~\citep{moura2021lean}. Only the kernel is trusted, since everything else is re-checked. A theorem may also depend on axioms. Lean developments routinely use three standard ones (propositional extensionality, choice and quotient soundness). We call a theorem \emph{kernel-only} when its axioms are among these three. The command \pa lists the axioms a theorem depends on.

\paragraph{How trust widens.}
Four mechanisms let a theorem rest on more than the kernel (points 3--5 in \cref{fig:pipeline}).
\begin{itemize}
\item \textbf{\sorry} closes any goal. Lean reports it as a warning, so a project with \sorry builds and passes CI.
\item \textbf{User axioms} are accepted without proof. An axiom asserting a proposition can hide an unproved claim; an inconsistent one proves \lean{False}. Declaring an uninterpreted primitive of an inhabited type instead underspecifies the model and does not lower its checking class.
\item \textbf{Native evaluation.} \nd proves a decidable statement by running compiled code and trusting its result. The trusted base then includes the compiler, the runtime and any function whose implementation was replaced for compilation (\lean{@[implemented\_by]}, \lean{@[extern]}). \bvd~\citep{boving2025bitvector} uses a proved reflection checker: the code it runs, a bit-blaster and an LRAT proof checker, is itself proved correct in Lean, so the extra trust is the compiler and runtime.
\item \textbf{Kernel bypass.} The option \lean{debug.skipKernelTC} adds declarations without kernel checking. \pa cannot see it: a theorem of type \lean{False} added this way is reported as depending on no axioms.
\end{itemize}
The first three are visible in a theorem's \emph{axiom closure}, the set of axioms it transitively depends on. The last one is not.

\paragraph{The model connection.}
Even a kernel-only theorem is about Lean definitions (point~1). Between those definitions and real hardware there may be a front end that produced the model from Verilog, Sail or MLIR, or an emitter that prints Verilog from it. If these steps are unverified, they are part of what a reader must trust. A theorem can also be correct yet say little, for example when its hypotheses can never hold (point~2).

\paragraph{The build.}
Finally, a theorem is checked only if the build compiles its module (point~5). A module that the documented build or CI never compiles is not checked by it, even if the build is green.

\subsection{The Lean Proof Trust Profile}\label{sec:levels}
A result's trust profile C/B records how Lean checked it (C0--C3) and what object it is about (M, T or A).
We call this the \emph{Lean Proof Trust Profile}, written C/B, for example C2/A.

\begin{center}
\small
\begin{tabularx}{\linewidth}{@{}l X@{}}
\toprule
Class & Meaning \\
\midrule
C0 & \sorry, a proposition or arbitrary-\lean{Sort} axiom, or a kernel bypass. \\
C1 & Native execution with an unverified project implementation override. \\
C2 & Native execution trusting only compiler and runtime beyond Lean definitions; the runtime includes core-library \lean{@[extern]}/\lean{@[implemented\_by]} code. \\
C3 & Kernel-only: no axioms beyond the three standard ones. \\
\midrule
M & A Lean model with no claimed link to an external artifact. \\
T & A model linked to an artifact by an unverified translator or emitter. \\
A & The artifact itself, for example the bytes of a netlist file. \\
\bottomrule
\end{tabularx}
\end{center}
C0--C3 applies to any Lean development, and M/T/A to any external artifact, including a binary or circuit file.
A verified translator or emitter would move a result from T to A.
We retain C1 although no counted theorem is C1: it identifies unverified \lean{implemented\_by}/\lean{extern} shortcuts that native evaluation would otherwise hide.
Boundary A removes the translator, but not all trust: the reader still trusts the Lean formalization of the file format and the top-level specification. An \emph{end-to-end} result is C3/A. A project's \emph{profile} is the range over the headline results it presents as finished: an unfinished proof is left out, but an assertion advertised as automatically proved counts. The appendix lists these results.

\section{The Lean Hardware Landscape}\label{sec:landscape}

\begin{table*}[t]
\centering\scriptsize
\caption{The \nTaxonomy Lean~4 hardware works found up to 7 December 2026, by hardware layer and by the trust surface of their headline claim. $^\dagger$: audited in this paper. $^\ast$: documents an LLM or agent workflow. The full list is in \cref{tab:taxfull}.}
\label{tab:taxonomy}
\begin{tabular}{@{}>{\raggedright\arraybackslash}p{2.2cm}>{\raggedright\arraybackslash}p{4.4cm}>{\raggedright\arraybackslash}p{4.4cm}>{\raggedright\arraybackslash}p{4.4cm}@{}}
\toprule
Layer & Kernel-only ($\approx$ C3/M--T) & Verified checker ($\approx$ C2) & Unverified front end (/T on import)\\
\midrule
Gate \& arithmetic & FloatLib~\citep{george2026floatlib}, FloatSpec~\citep{beneficialaifoundation2026floatspec}, systolic-abft-checker$^\dagger$~\citep{amarelyy2026systolic} & PacSat$^\dagger$~\citep{kaufmann2026composing}, Width-independent bitvectors~\citep{bhat2025width}, bv\_decide/LeanSAT~\citep{boving2025bitvector} & ARCH HDL floating point~\citep{zhao2026floating}\\
RTL \& HDLs & CktFormalizer/CktLean$^\ast$~\citep{xiong2026cktformalizer}, HDLean$^\dagger$~\citep{nathsou2026hdlean}, LambdaHDL$^\dagger$$^\ast$~\citep{lambdaclass2026lambda}, Sparkle$^\dagger$~\citep{hashimoto2026sparkle}, ruby-lean$^\dagger$~\citep{satnam2026ruby} & -- & CircuitProver$^\ast$~\citep{yang2026circuitprover}, LeanHardware/LeanRTL$^\dagger$$^\ast$~\citep{fang2026leanhardware}, QiMeng-TheoremV$^\ast$~\citep{cao2026qimeng}, Rtl2lean$^\ast$~\citep{lyu2026rtl}\\
Compilers \& IRs & Graphiti$^\dagger$~\citep{herklotz2026graphiti}, Lean-MLIR$^\dagger$~\citep{bhat2024peephole}, Verified RISC-V instruction selection~\citep{salinhkuhn2026selection}, Wavelet$^\dagger$~\citep{lin2026flow} & -- & --\\
ISA \& memory & Composable MSI coherence~\citep{camaioni2026composable}, Formalizing PTX$^\ast$~\citep{koska2026ptx}, Heterogeneous coherence~\citep{zhang2026coherence}, Salt application-to-silicon$^\ast$~\citep{hickey2026authority} & LNSym$^\dagger$~\citep{leanprover2026lnsym} & sail-riscv-lean$^\dagger$~\citep{opencompl2026riscv}\\
Security \& ZK & Barrett one-bit barrier~\citep{iskander2026barrett}, Fresh masking composition~\citep{iskander2026fresh}, PQC ring foundations~\citep{iskander2026ring}, Prime-Field PINI~\citep{iskander2026prime} & -- & Jolt-QED~\citep{biswas2026jolt}, SP1/Clean~\citep{succinctlabs2026spone}\\
\bottomrule
\end{tabular}

\end{table*}

To place our study in context and to choose what to audit, we made a targeted search of Lean~4 hardware work from 2023 through the cutoff of 7 December 2026, rather than a systematic review. We searched arXiv, DBLP, Scholar-style web queries, GitHub and Reservoir, pairing Lean with hardware/RTL, ISA/memory, arithmetic and certificate-checking terms (queries in \cref{app:taxonomy}). A paper, its preprint and its repository count as one work, and every entry was checked against a primary source. The landscape is released as a living registry at \repourl\ and accepts additions through pull requests. This gives \nTaxonomy works; \nTaxRepoOnly of them exist only as repositories, and \nTaxLLM document an LLM-assisted workflow.

We classify each work along two axes (\cref{tab:taxonomy}). The \emph{layer} is where the result sits in the hardware stack, from gates and arithmetic to instruction sets and security. The \emph{trust surface} records how the headline claim is checked and where its hardware comes from: kernel-checked proofs about a model written in Lean (\emph{kernel-only}), native execution of a verified checker (\emph{verified checker}), or proofs about an externally written artifact imported by an unverified tool (\emph{unverified front end}). The kernel-only class does not mean end to end: Lean-native HDLs and compilers still print Verilog or IR through unverified emitters, a boundary we separate in RQ2. For the twelve audited works the cell follows our audit; for the others it follows the authors' descriptions and a look at their sources. The map records the main claim, so it is coarser than the per-theorem profiles of \cref{tab:audit}: Sparkle is kernel-only for its documented source-to-IR path although other modules use \sorry and native evaluation, and the compiler frameworks Graphiti and Lean-MLIR are classified by their theorems about their own IR semantics, with import/export boundaries left to RQ2. Three observations stand out.

\paragraph{Most of the field is kernel-checked, but about models.}
\nTaxKernel of the \nTaxonomy works are kernel-only. In the RTL and compiler rows, however, the guarantee concerns a Lean design or intermediate representation. Whether it carries over to the emitted Verilog or to an external compiler pipeline is a separate question, and no work in these rows answers it formally.

\paragraph{Only certificate checking reaches the artifact.}
Most verified-checker works build on two certificate checkers: the SAT pipeline behind \bvd~\citep{boving2025bitvector}, which LNSym uses for its ISA proofs, and PacSat, which combines algebraic and SAT certificates for circuits~\citep{kaufmann2026composing}. The width-independent bitvector work instead runs a verified automata decision procedure natively~\citep{bhat2025width}. PacSat is the only work whose theorem is about the bytes of a circuit file rather than a Lean model. This is the guarantee whose cost we measure in RQ3.

\paragraph{Imported hardware means unverified front ends, often with LLMs.}
Every work whose headline claim concerns externally written Verilog relies on an unverified importer, and all of them document an LLM workflow. Disclosed LLM workflows occur in \nTaxFrontLLM of \nTaxFront front-end entries and \nTaxKernelLLM of \nTaxKernel kernel-only entries. These are descriptive observations from disclosed workflows in a small selected sample, not a correlation; absence of disclosure does not establish absence of LLM use.

\section{Study Design}\label{sec:study}

\paragraph{Corpus.}
From the landscape we selected public repositories that we could build and that contain hardware proofs or a hardware model used by proofs. The audit set was fixed before the landscape search ended, so a few later-found candidates (floating-point libraries, a zkVM circuit library and developments merged into Lean-MLIR) were not audited (\cref{sec:threats}). This gives twelve projects (\cref{tab:audit}): four embedded HDLs (Sparkle, LambdaHDL, HDLean, ruby-lean), two verified hardware compilers or IRs (Graphiti, Wavelet), the Lean-MLIR compiler framework, two ISA models (LNSym, sail-riscv-lean, generated from Sail semantics~\citep{armstrong2019isa}), a systolic-array checker, the PacSat certificate checker~\citep{kaufmann2026composing}, and the LeanHardware intent-to-RTL flow. We built each one at a pinned commit with its own toolchain and without changing its sources (\cref{tab:corpus}). Two are borderline: the systolic-array checker is built by a script rather than Lake, and sail-riscv-lean is a generated ISA model with a single theorem, which we include because proofs about RISC-V code inherit its trust.

\paragraph{RQ1: what is checked.}
We first ran each project's documented build and CI command. We then compiled every remaining proof module, separating \emph{documented} targets (those named by the README, CI or paper artifact) from \emph{supplemental} ones.
For every theorem in the built modules we computed its axiom closure, as \pa does but for all theorems at once, and classified the theorem by its additional trust (\cref{sec:levels}), retaining tactic names as descriptive counts. Compiler-generated lemmas are excluded. We cross-checked a sample of the closures against Lean's own implementation and found no disagreement.
We scanned sources for literal kernel-switch options, axiom declarations, implementation overrides and unsafe declarations, and inspected the code reached by native evaluation. To cover indirect bypasses, we replayed every counted module through the kernel with \lean{leanchecker} (from the lean4checker project), or with a validated replay adapter for the two toolchains that lack it (\cref{app:audit}).

\paragraph{RQ2: what the theorems are about.}
For each project we read the README, paper and build scripts to identify what connects its Lean model to hardware, and assigned the trust profile of \cref{sec:levels} to its headline results. We then spot-checked 24 headline theorems for vacuity: hypotheses that cannot hold together, conclusions that follow without the real argument, and specifications defined by the implementation. Where possible we exhibited a concrete witness in Lean.

\paragraph{RQ3: what reaching the artifact costs.}
We compare three ways of checking the same hardware fact (\cref{tab:tiers}).
The uncertified \emph{raw} tool gives an answer with no evidence. The \emph{external} flow has the tool produce a certificate and checks it with an external checker; for SAT proofs that checker, \lean{cake\_lpr}~\citep{tan2021cake}, is itself formally verified. All \emph{in-Lean} results use one tool, PacSat~\citep{kaufmann2026composing}, in its default configuration, proving a theorem from the circuit file bytes. Only the EPFL flows check the same certificate (LRAT); the multiplier flows use different AMulet2 modes. The external flows trust an unverified encoding: our Python miter-to-CNF translation for equivalence, and AMulet2's circuit-to-polynomial translation for multipliers.
We use two standard workloads. The first is combinational equivalence checking, solved by SAT: each of the 20 circuits of the EPFL benchmark suite~\citep{amaru2015epfl} against a version optimized by the ABC synthesis tool. The second is multiplier verification, solved algebraically: the sixteen 64-bit designs from the AOKI multiplier generator~\citep{homma2006arithmetic} used in the PacSat evaluation. To see how cost grows with size, we also generate $n\times n$ multipliers for $n=4$ to $64$ and verify each one both ways: algebraically, and by SAT equivalence checking against the netlist that Yosys synthesizes for the same function.
We report single-threaded CPU time and peak memory on two 64-core servers with the same CPU, with limits of 1\,h elapsed per external step and 2\,h per Lean check; reported times are CPU times. All flows of one instance ran on the same server. Lean times include loading the Lean libraries, which is what a user pays for a standalone check. Details of the setup are in \cref{app:setup}.

\begin{table}[t]
\centering\small
\caption{The three flows compared in RQ3. External checking trusts the unverified miter-to-CNF (equivalence) or circuit-to-polynomial (multiplier) encoding; the in-Lean theorem starts from circuit file bytes. Only EPFL shares the same LRAT certificate.}
\label{tab:tiers}
\begin{tabular}{@{}l p{5.2cm} p{6.4cm}@{}}
\toprule
 & Equivalence checking & Multipliers\\
\midrule
Raw & ABC \lean{cec}, CaDiCaL, Kissat & AMulet2 \\
External & CaDiCaL LRAT proof, checked by \lean{cake\_lpr} & AMulet2 PAC and LRAT proofs, checked by Pacheck2 and \lean{cake\_lpr}\\
In-Lean & same LRAT proof, checked in a Lean theorem & PacSat theorem about the circuit file\\
\bottomrule
\end{tabular}
\end{table}

\section{RQ1: Is What the Projects Claim Actually Checked?}\label{sec:rq1}

\begin{table*}[t]
\centering\footnotesize\setlength{\tabcolsep}{4pt}
\caption{What the theorems of the twelve projects rest on. Each theorem is counted once, under the weakest thing it depends on (\sorry, then axiom, \nd, \bvd, kernel only). \emph{Doc.\,\%}: share of theorems in documented targets. \emph{Profile}: trust profile of the completed headline results (\cref{sec:levels}); \emph{All theorems}: range over every counted theorem. $^\ast$: includes assertion theorems that are admitted with \sorry although an example calls them proved. sail-riscv-lean is a model with no headline proof. PacSat (K--S): the Kaufmann--Saccomani artifact.}
\label{tab:audit}
\begin{tabular}{@{}l r r r r r r r l l@{}}
\toprule
Project & Thms & Kernel & \bvd & \nd & Axiom & \sorry & Doc.\ \% & Profile & All theorems\\
\midrule
LeanHardware & 4{,}632 & 3{,}339 & 85 & 1{,}208 & 0 & 0 & 100 & C2--C3/T & C2--C3/T\\
LNSym & 2{,}907 & 2{,}696 & 196 & 1 & 0 & 14 & 86 & C2--C3/M & C0--C3/M\\
Sparkle & 2{,}288 & 2{,}081 & 104 & 92 & 0 & 11 & 6 & C0--C3/T$^\ast$ & C0--C3/T\\
Graphiti & 1{,}124 & 1{,}041 & 0 & 0 & 2 & 81 & 100 & C3/T & C0--C3/T\\
HDLean & 880 & 880 & 0 & 0 & 0 & 0 & 100 & C3/T & C3/T\\
Lean-MLIR & 762 & 641 & 34 & 1 & 18 & 68 & 38 & C3/T & C0--C3/T\\
ruby-lean & 585 & 583 & 2 & 0 & 0 & 0 & 100 & C3/M & C2--C3/M\\
Wavelet & 564 & 564 & 0 & 0 & 0 & 0 & 80 & C3/T & C3/T\\
LambdaHDL & 304 & 304 & 0 & 0 & 0 & 0 & 100 & C3/T & C3/T\\
PacSat (K--S) & 228 & 227 & 0 & 1 & 0 & 0 & 100 & C2/A & C2--C3/A\\
systolic-abft & 19 & 19 & 0 & 0 & 0 & 0 & 100 & C3/M & C3/M\\
sail-riscv-lean & 1 & 1 & 0 & 0 & 0 & 0 & 100 & --/T (model) & C3/T\\
\midrule
Total & 14{,}294 & 12{,}376 & 421 & 1{,}303 & 20 & 174 & & & \\
\bottomrule
\end{tabular}

\end{table*}

\begin{figure}[t]
\centering
\includegraphics[width=\linewidth]{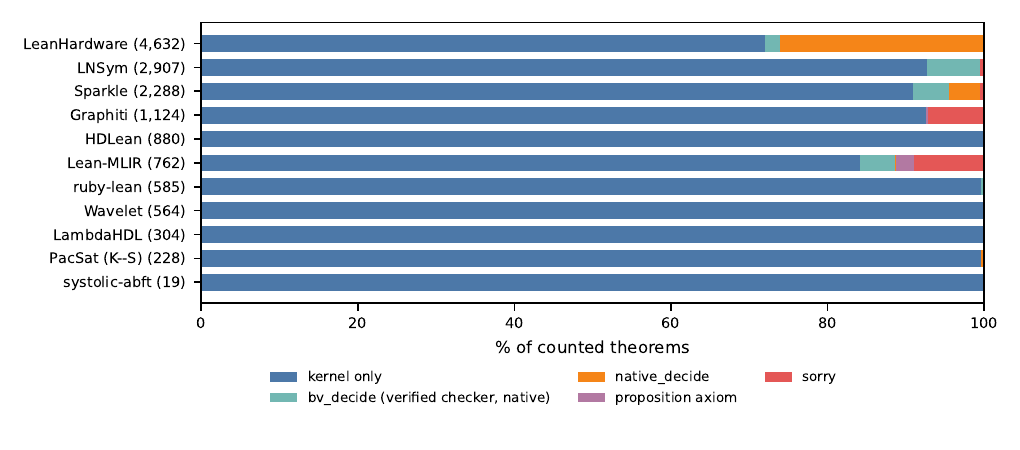}
\caption{Share of each project's theorems by class (number of theorems in parentheses). sail-riscv-lean, a model with one theorem, is omitted.}
\label{fig:bars}
\end{figure}

\Cref{tab:audit,fig:bars} summarize the audit. Of the \nUser counted theorems in built modules, \pctKernel\% are kernel-only, and HDLean, LambdaHDL, Wavelet and systolic-abft are kernel-only throughout. Most of the rest use \bvd (\nBvd theorems), whose checker is itself verified, or \nd (\nNative theorems, nearly all in LeanHardware, which documents this). \nSorry theorems depend on \sorry and \nCustom on proposition-asserting axioms; distinguishing uninterpreted primitives leaves these counts unchanged. All twelve projects build at their pinned commits.
Raw counts need context. Native evaluation is mostly intentional and documented: LeanHardware's README states that its headline bridges \lean{rtl\_isa\_refinement} and \lean{rtl\_cycle\_refinement} rely on \nd (C2), while \lean{drained\_refinement} is C3, and PacSat's one \nd theorem runs a checker whose soundness is kernel-checked (C2). Of Lean-MLIR's \sorry theorems, 31 are deliberate Hacker's Delight statement templates that its CI counts as open problems, and sail-riscv-lean's 75 uninterpreted ISA primitives are model assumptions that its one theorem does not use (\cref{app:audit}).
Because native evaluation trusts any \lean{@[implemented\_by]} or \lean{@[extern]} override, we inspected the code each natively evaluated theorem runs. We found no unverified hand-written override in any audited proof, only core runtime primitives, compiler-generated helpers, one Lean-MLIR override proved equal to its specification, and (in LNSym and PacSat) verified checkers. Given our review of that one override, no counted theorem is C1; the released tool keeps it in C1 until the user declares it proved (\cref{app:tool}).
Seen from a distance, then, ``verified in Lean'' mostly holds. The exceptions are rare, but none of them is visible in a green build, and several sit exactly where a reader would look for evidence.

\paragraph{Finding 1: a green build can check less than it seems, and \pa can miss what it skips.}
In several projects the default build does not compile the modules that carry the headline proofs; separate scripts do. Sparkle's proof package, separate from its main package, has no build target at all: its documented build prints ``Nothing to build'' and succeeds, so the documented builds cover only 6\% of Sparkle's theorems. In Lean-MLIR, a CI step named ``Test InstCombine'' compiles a module that is an empty file, so the 367 generated test files it should cover are never checked.
Those generated files also switch kernel checking off with \lean{set\_option debug.skipKernelTC true}. No audited theorem is affected, since the files are never built. Had the CI step worked, however, \pa would have reported thousands of unchecked theorems as kernel-only. We therefore replayed every counted module through the kernel with \lean{leanchecker}~\citep{leanprover2026lean4checker}, or a validated adapter on the two toolchains that lack it: all \nReplayModules module/toolchain pairs pass, so none of the \nReplayTheorems counted theorems bypasses the kernel.

\paragraph{Finding 2: \sorry hides behind automation.}
Sparkle's \lean{verilog!} macro turns each Verilog assertion into a Lean theorem, and emits every one of them as \lean{by sorry}; a code comment explains that proving them automatically could hang. The example in a CI-checked module, however, says the assertion theorem is ``AUTO-GENERATED and AUTO-PROVED by bv\_decide''. A reader of that file would believe the assertion is proved.
Elsewhere \sorry marks honest work in progress. In LNSym it closes the theorems that finish the SHA-512 and GCM proofs, in Graphiti it sits in its liveness developments, and in Lean-MLIR it marks open benchmark problems; none of these projects claims such results as complete.

\paragraph{Finding 3: an axiom proves \lean{False}.}
A Lean-MLIR test module declares an axiom for ``bounded model checking up to bitwidth~64'':
\begin{center}
\lean{axiom AxBoundedModelCheck \{P : Nat $\to$ Prop\} (bound : Nat) : P bound $\to$ $\forall$ i, P i}
\end{center}
It states that a property true at one number is true at all numbers. Choosing \lean{P i := (i = 0)} gives \lean{1 = 0}; a two-line proof of \lean{False} from it checks against the project's build. Sixteen theorems depend on it. They are tests, not the project's main results, but they show how easily an unchecked assumption enters a Lean development.

\begin{answer}{Answer to RQ1}
Most counted theorems in the built modules are kernel-only by their dependencies (\pctKernel\%). The exceptions are rare but invisible to a green build: proofs that a macro leaves as \sorry while its documentation says otherwise, an inconsistent axiom, and CI that checks less than its name promises. Checking a project therefore requires axiom closures, kernel replay, a source scan and a look at what its build compiles.
\end{answer}

\section{RQ2: What Are the Checked Theorems About?}\label{sec:rq2}

A theorem can be checked by the kernel and still be about the wrong object, or say less than its name suggests. We look at both.

\paragraph{Finding 4: no headline claim is kernel-only about the artifact.}
The Profile column of \cref{tab:audit} gives each project's trust profile; \cref{tab:levels} in the appendix gives the reasons.
The HDLs (Sparkle, LambdaHDL, HDLean, ruby-lean) prove properties of designs written in Lean. Their claims about the Verilog they produce rest on unverified printers. HDLean comes closest, with proved round trips for its word-level representation, but not for the emitted text.
The projects that import hardware do so through unverified translators: Sparkle's Verilog macro, LeanHardware's Yosys-based importer and sail-riscv-lean's Sail-to-Lean translation. Their theorems are about the translated model (boundary T), however carefully they are checked.
The compilers (Graphiti, Wavelet, Lean-MLIR) verify the semantics of their intermediate representations but reach external toolchains through unverified parsers or back ends. LNSym's Arm model is written by hand and validated by co-simulation, with no claimed formal link to the hardware (boundary M). The systolic-array checker's RTL is verified separately with a model checker, and not linked to its Lean model.
Only PacSat states its theorem about the hardware artifact itself, the bytes of an AIGER file. Its proof evaluates a verified checker natively (C2/A). No project reaches C3/A.

\paragraph{Finding 5: headline theorems are not vacuous, but some are narrower than their names.}
None of the 24 headline theorems or theorem groups we checked is vacuous or trivial. For most we exhibited a concrete witness in Lean. For example, a single input meets every hypothesis of the systolic checker's error-location theorem, and evaluating PacSat's parsed 4-bit multiplier on $3\times 5$ gives 15. This matters because PacSat's parser falls back to a default circuit on malformed input, and a fallback on both sides would make the equivalence trivially true. Three theorems, however, cover less than their names suggest:
\begin{itemize}
\item LeanHardware's \lean{rtl\_isa\_refinement} compares the RTL with an ISA reference that steps only on the instructions the pipeline itself retires. As its documentation says, it is a safety property: a pipeline that retired nothing would also satisfy it. A separate theorem (\lean{drained\_refinement}) covers progress, but nothing composes it with the RTL result.
\item Graphiti's loop-rewrite refinement is proved for a version of the rewrite that uses a ghost component. The executable rewrite uses the real component, and we found no theorem relating the two.
\item LNSym's SHA-512 theorem covers eight instructions of one loop iteration on a single block, not the functional correctness of SHA-512.
\end{itemize}
None of these is an error. Each is a gap between what a theorem's name suggests and what it states, which only a reader of the statement can see.

\begin{answer}{Answer to RQ2}
Lean hardware theorems are about Lean models. Every audited project links its model to hardware through an unverified translator or emitter, or claims no link at all, and only certificate checking (PacSat) states a theorem about the artifact itself. Headline theorems are meaningful, but their names can overstate their scope.
\end{answer}

\section{RQ3: What Does It Cost to Reach the Artifact?}\label{sec:rq3}

\begin{table}[t]
\centering\small
\caption{Cost of certification. \emph{ext/raw}: external certified flow over the uncertified tool. \emph{Lean/ext}: in-Lean flow over the external flow, both including proof generation. Ratios are medians over instances whose denominator takes at least 1\,s. Lean times include loading the libraries. CEC: combinational equivalence checking; RSS: peak resident memory. The SAT sweep solved 4 of 9 attempted widths (12 planned); its stop rule is in \cref{app:setup}.}
\label{tab:costsummary}
\begin{tabular}{@{}l r r r r r@{}}
\toprule
Workload & Certified & ext/raw & Lean/ext & Lean check & Lean RSS\\
 & in Lean & median & median & (s, range) & (GiB, range)\\
\midrule
EPFL, raw $<$ 1\,s & 10/10 & -- & -- & 3.3--5.2 & 2.1--2.2\\
EPFL, raw $\geq$ 1\,s & 5/10 & 1.50 & 1.49 & 4.0--2{,}271.6 & 2.2--94.4\\
AOKI, 64-bit & 16/16 & 1.56 & 12.32 & 13.1--247.4 & 2.8--3.9\\
Sweep, algebraic & 12/12 & -- & -- & 3.8--14.4 & 2.5--2.8\\
Sweep, SAT CEC & 4/9 & 1.90 & 1.19 & 7.2--207.4 & 2.1--15.3\\
\bottomrule
\end{tabular}

\end{table}

\begin{figure*}[t]
\centering
\includegraphics[width=\linewidth]{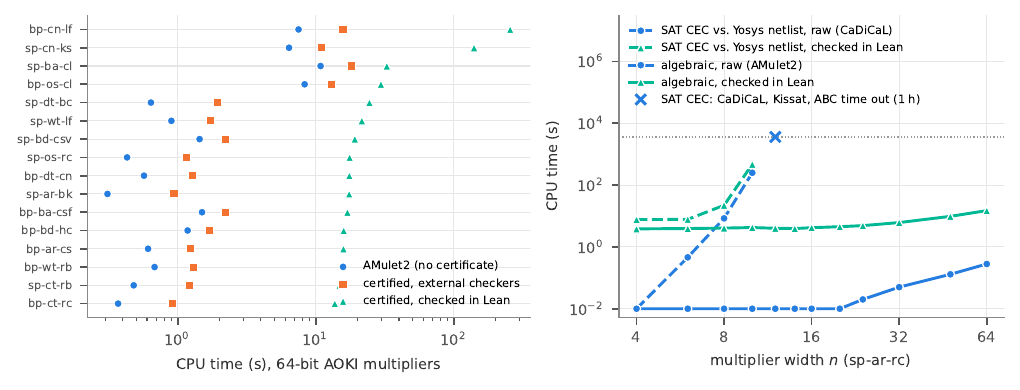}
\caption{Multiplier verification. Left: the 64-bit AOKI designs, sorted by in-Lean time. Right: generated multipliers by width. Solid lines: algebraic route. Dashed lines: SAT equivalence checking against Yosys's optimized netlist; the cross marks where all SAT-based checkers exceed the 1\,h limit.}
\label{fig:mult}
\end{figure*}

RQ2 showed that only certificate checking states theorems about the hardware artifact. We ask whether this guarantee is practical for combinational equivalence checks and multipliers. \Cref{tab:costsummary} summarizes the measurements; per-instance EPFL and AOKI data are in \cref{app:cost}, and the width sweep is plotted in \cref{fig:mult}.

\begin{figure}[t]
\centering
\includegraphics[width=0.55\linewidth]{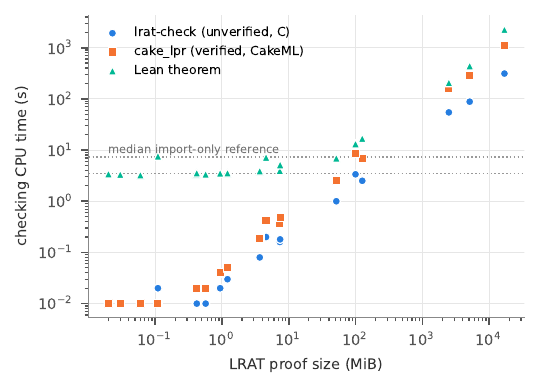}
\caption{Proof checking time against proof size for the EPFL equivalence checks: the unverified C checker \lean{lrat-check}, the verified \lean{cake\_lpr}, and the in-Lean theorem. Dotted lines: median time to only load Lean's libraries, measured separately on each of the two servers (\cref{app:setup}).}
\label{fig:checkers}
\end{figure}

\paragraph{Finding 6: checking certificates inside Lean costs a small factor.}
For the five EPFL designs that take the solver at least a second, producing and externally checking an LRAT proof costs a median $\epflExtOverRaw\times$ the uncertified solver, and moving the check into Lean costs another $\epflLeanOverExt\times$ (per-design ratios in \cref{tab:epfl}). The solver dominates both flows; the Lean check alone takes about $\epflLeanOverCake\times$ as long as \lean{cake\_lpr} (\cref{fig:checkers}). On small designs the Lean check takes a few seconds, almost all of it loading the libraries once per file.
For the 64-bit multipliers, the in-Lean flow costs a median of $\aokiLeanOverExt\times$ the external one, yet still takes only seconds to minutes per design (\cref{fig:mult}, left). The two flows check different certificates (\cref{tab:tiers}), so we separated checker speed from certificate size (\cref{tab:aoki}). For \aokiSizeRatioTypicalN of the 16 designs the Lean file is only \aokiSizeRatioTypical\unskip$\times$ the size of the PAC proof, but on those designs checking it takes a median $\aokiChkRatio\times$ as long as Pacheck2 and \lean{cake\_lpr} together (net of Lean's library loading), so the gap is mostly checker speed. In the other two designs, \aokiBigCert, the Lean certificate is \aokiBigCertRatio\unskip$\times$ larger, but the overall ratio is the lowest (\aokiBigCertLE\unskip$\times$) because their external flows are slow too. PacSat already reports Lean timings on all 192 AOKI multipliers, with checking taking a median $13\times$ as long as producing the certificate~\citep{kaufmann2026composing}; computed the same way, our 16 designs give $\aokiChkOverGen\times$ (net of library loading).
On the single largest instance, \epflLargestDesign, our encoding embeds and parses a whole \epflLargestProof\,GiB proof string. The verified external checker \lean{cake\_lpr} checks it in \epflLargestCake\,s with \epflLargestCakeRSS\,GiB, while Lean needs \epflLargestLean\,s and \epflLargestLeanRSS\,GiB with this encoding. We did not test whether another encoding, for example one that streams the proof instead of holding it as one string, would reduce this.

\paragraph{Finding 7: the solver, not the checker, is the bottleneck.}
\nEpflCertified of the 20 EPFL designs are certified in Lean. The other \nEpflUnsolved are arithmetic circuits on which CaDiCaL, the solver that produces our proofs, finds no answer within an hour. ABC's equivalence checker, which combines simulation with SAT sweeping, proves each of them in \epflUnsolvedAbc\,s, but it produces no certificate. For these designs, what is missing is a proof-producing equivalence checker, not a faster proof checker.
Multipliers show the same pattern (\cref{fig:mult}, right). Checking a generated multiplier against Yosys's optimized netlist with SAT works up to width~\sweepCecMaxWidth; at widths \sweepCecFirstTO--24 none of the SAT-based checkers finished within an hour, and larger widths were not attempted. The algebraic route instead certifies every width up to \sweepAlgMaxWidth, with a Lean check of at most \sweepAlgTopLean\,s.

\paragraph{Finding 8: algebraic certification depends on netlist structure.}
The algebraic route needs netlists whose structure it recognizes. We also ran it on the netlists that Yosys produces for the same multipliers. On its Booth-encoded and ABC-optimized netlists, AMulet2 crashed or ran out of time already at widths between 4 and 10. With ABC optimization disabled, uncertified AMulet2 verifies the netlist instantly, but its proof for Lean does not finish within an hour at width~8. The reason is how the tool certifies one step. Algebraic verification first replaces the final adder by a simpler one; in the mode that produces proofs for Lean, AMulet2 justifies this replacement against the whole circuit rather than the adder alone, and when that fails it falls back to an exponentially large proof. The certified tool thus fails on inputs the uncertified tool handles. This depends on the synthesis flow, not on Booth encoding as such: the AOKI suite contains Booth multipliers, and all of them are certified.
In practice, a Lean guarantee obtained this way covers a reference netlist with the expected structure. Linking it to the netlist that synthesis actually produces requires equivalence checking, which is exactly the SAT route whose limits Finding~7 shows.

Sequential designs would need transition-system encodings and invariant or model-checking certificates. Emitters need a checked link between Lean design semantics and the emitted bytes; our experiments do not measure either extension.

\begin{answer}{Answer to RQ3}
For the combinational equivalence checks and multipliers studied, checking certificates inside Lean adds a small factor over external checkers. Solver completion and netlist structure limit coverage; on the single largest instance our whole-proof string encoding uses \epflLargestLeanRSS\,GiB.
\end{answer}

\section{Recommendations}\label{sec:recommendations}

Each problem we found is cheap to detect once someone looks. We turn the findings into a checklist and a tool.

\paragraph{For authors and reviewers.}
\begin{enumerate}
\item \textbf{State the axioms of each headline theorem}, as printed by \pa, and say which non-standard ones are intended. LeanHardware's README does this well.
\item \textbf{Make the documented build and CI compile the headline theorems}, and make them fail on \sorry, for example with warnings as errors for those modules.
\item \textbf{Keep \sorry out of generated code.} A macro that produces proof obligations should discharge them or report them as open, and its documentation should say which.
\item \textbf{Avoid unproved proposition axioms.} Declare uninterpreted primitives as such (e.g.\ \lean{opaque} with an implementation where one exists), and document their intended behavior.
\item \textbf{Never ship \lean{debug.skipKernelTC}}, and replay built modules through the kernel with \lean{leanchecker}.
\item \textbf{Name the model connection}: what produced the Lean model or consumes it, whether that step is verified, and whether the theorem is about a Lean design, a translated model or the artifact itself.
\end{enumerate}
Items 1, 2, 4 and 5 can be checked mechanically; items 3 and 6 need a reader.
The following fictional example is a five-line template; \lean{lean-trust-audit statement} generates it for authors to complete.
\begin{answer}{Trust Statement (example)}
\textbf{Profile:} C3/T for a FIFO refinement proof.\\
\textbf{Headline theorems and \pa:} \lean{fifo\_refines}; \lean{[propext, Classical.choice, Quot.sound]}.\\
\textbf{Build + replay command:} \lean{lake build Fifo.Proofs}; \lean{leanchecker Fifo.Proofs}.\\
\textbf{Trusted boundary:} unverified Verilog emitter; Lean model and specification.\\
\textbf{Scope caveat:} synchronous functional behavior; excludes timing and physical faults.
\end{answer}

\paragraph{For tool builders.}
Certificate checking inside Lean is practical for the combinational tasks studied here (RQ3). The gaps are proof-producing equivalence checking for hard arithmetic circuits, and algebraic certificates that do not depend on the netlist structure that synthesis happens to produce.

\paragraph{\lean{lean-trust-audit}.}
We release the audit of RQ1 as a tool that audits any built Lake project; hardware is our case study. It computes the axiom closure of every theorem, separates \bvd from \nd, inspects the code that native evaluation runs, scans sources for kernel bypasses, and has a CI mode that exits non-zero when a theorem depends on \sorry, a user axiom or skipped kernel checking. The tool and reporting template are released at \repourl. It complements existing tools: \lean{axiom-audit}~\citep{leanprovercommunity2026axiomaudit} checks axioms against an allowlist, and \lean{leanchecker} replays modules through the kernel. On all twelve audited projects, the tool reproduces our audit theorem by theorem, once the one override we reviewed is declared proved (\cref{app:tool}).

\section{Related Work}\label{sec:related}

\paragraph{Hardware verification in other proof assistants.}
Hardware verification in higher-order logic goes back to Camilleri, Gordon and Melham~\citep{camilleri1986hardware}. Other ecosystems faced the same model-connection question that we study. In HOL4, a proof-producing translator links circuits to Verilog~\citep{loow2019proof}, the Lutsig compiler carries properties down to netlists~\citep{loow2021lutsig}, and a verified compiler was connected to a verified processor~\citep{loow2019verified}. In Coq, Kami~\citep{choi2017kami} and K\^oika~\citep{bourgeat2020essence} verify hardware designs written in the prover, while Fe-Si's Verilog back end is unverified~\citep{braibant2013formal}. Coq also hosts Vericert's verified C-to-Verilog synthesis~\citep{herklotz2021formal} and Cava/Silver Oak's circuit proofs with an explicitly unverified SystemVerilog back end~\citep{projectoak2026silveroak}. ACL2 has a long industrial record~\citep{hunt2017industrial,russinoff1998ieee,goel2017engineering}. In our terms, a proof-producing translator moves a result from boundary T to A; the Lean projects we audited do not yet have one.

\paragraph{Trusting proof checkers.}
\citet{pollack1998believe} asks what it takes to believe a machine-checked proof, and the de Bruijn criterion asks that proofs be checkable by a small program~\citep{barendregt2005challenge}; running compiled code instead of checking a proof strains this criterion, which is what \nd does. Kernels have themselves been verified~\citep{harrison2006towards,kumar2016self}, and Lean has independent checkers~\citep{carneiro2024lean,ammkrn2026nanoda}. \citet{monniaux2022trusted} analyze the trusted computing base of the CompCert verified compiler, the closest analogue to our study for a single system. Lean's own tools check axioms against an allowlist~\citep{leanprovercommunity2026axiomaudit}, replay modules through the kernel~\citep{leanprover2026lean4checker}, or compare a proof with a trusted statement~\citep{leanprover2026comparator}; our tool combines these checks with native-code inspection and source scans on any built Lake project.

\paragraph{Proof certificates.}
DRAT and LRAT make SAT refutations independently checkable~\citep{wetzler2014drat,cruzfilipe2017rat}, with verified checkers in Coq, ACL2, Isabelle and CakeML~\citep{cruzfilipe2017rat,lammich2017efficient,tan2021cake}. Certificates also exist for hardware model checking~\citep{yu2021progress,froleyks2026certifaiger} and for algebraic multiplier verification~\citep{kaufmann2020pacheck,kaufmann2024calculus,kaufmann2021amulet}. Proof assistants use them to call external solvers soundly~\citep{armand2011modular,ekici2017smtcoq,bohme2010fast,mohamed2025leansmt,boving2025bitvector}, and PacSat brings SAT and algebraic certificates into a Lean theorem about a circuit file~\citep{kaufmann2026composing}. We measure what this last step costs.

\paragraph{Empirical studies of trust in verified artifacts.}
Our study connects the explicit assumptions of seL4~\citep{klein2009sel4}, the boundary bugs found by \citet{fonseca2017empirical} in verified distributed systems, and the proof-engineering concerns surveyed by \citet{ringer2019qed}; audits of \texttt{unsafe} in Rust offer a related empirical approach~\citep{evans2020rust}. For proof assistants, large libraries have been analyzed quantitatively~\citep{blanchette2015mining}, open \sorry placeholders in Lean projects have been collected as tasks for AI provers~\citep{letson2026sorrydb}, and Lean benchmark audits expose unsound assumptions and specification mismatches~\citep{ammanamanchi2026faults,ospanov2025minif2f,sosso2026isomorphism}; our audit and checklist turn these concerns into evaluation hygiene for LLM-generated proofs by checking axioms, kernel replay and claim scope. To our knowledge, ours is the first to audit trust boundaries across Lean hardware projects.

\section{Threats to Validity}\label{sec:threats}

\paragraph{Corpus.}
Twelve projects are a small sample of public, buildable work, and all of them are young and changing. The audit set was fixed before the landscape search ended, so some public repositories found later were not audited. Our results hold for the pinned commits; several projects may have changed since. Public-buildable selection underrepresents LLM-assisted front-end work: three of the four such works have no retrieved public repository. The landscape covers what we could find and verify, and its cells for unaudited works follow the authors' descriptions rather than our measurements.

\paragraph{Audit.}
Axiom closures were computed by our own implementation, cross-checked against Lean's on a sample with no disagreement. Counting theorems weighs every theorem equally although headline theorems matter more, which is why we discuss them individually. Trust profiles and vacuity verdicts involve judgment; the appendix and our artifact record the reasons. Lexical source scans can miss indirect bypasses, which is why we replayed every counted module through the kernel (\cref{app:audit}); code that no build compiles remains outside this check.

\paragraph{Cost study.}
The servers were shared, so we report CPU time, and repeated runs varied by a median of \varCVmedian\%. The two servers have the same CPU but differ in simultaneous multithreading, so we never compare times across them. Single-threaded tools on one machine type do not predict parallel or cloud performance. The width sweep uses a multiplier generator we wrote; every generated netlist was verified by AMulet2 and by the PacSat theorem, and up to width~10 also proved equivalent to an independent synthesis. All tools ran in their default configurations, and tuning, in particular of the PacSat flow, could change the ratios.

\section{Conclusion}\label{sec:conclusion}
``Verified in Lean'' is a strong claim when it means a kernel-checked theorem about the right object. In the twelve projects we audited it usually means a kernel-checked theorem; it rarely means the right object; and occasionally it means less than either. The gaps are cheap to detect and cheap to close: list the axioms of the headline theorems, make the documented build check them, keep \sorry and kernel switches out of generated code, and say what each theorem is about.
For the combinational equivalence checks and multipliers studied here, checking certificates inside Lean is affordable. Solver completion, netlist structure and our whole-proof string encoding limit these flows.

\paragraph{Data availability.} Our audit tool \lean{lean-trust-audit}, scripts, per-theorem data, cost measurements and multiplier generator are available at \repourl.

\bibliographystyle{plainnat}
\bibliography{refs}

\clearpage
\appendix
\section{Audited Projects}\label{app:corpus}

\begin{table}[h]
\centering\small
\caption{The audited corpus: commit, commit date and pinned toolchain of each project, and the wall time of its documented build on our servers. PacSat is the Zenodo artifact.}
\label{tab:corpus}
\begin{tabular}{@{}l l l l r@{}}
\toprule
Project & Commit & Date & Toolchain & Build (s)\\
\midrule
Graphiti & \texttt{6fde142e1ded} & 2026-10-04 & v4.34.1 & 387\\
HDLean & \texttt{c3808e57b342} & 2026-10-18 & v4.35.0 & 394\\
LambdaHDL & \texttt{f262f06b1e4b} & 2026-12-06 & v4.32.1 & 250\\
Lean-MLIR & \texttt{b8c4a771319a} & 2026-07-28 & nightly-2025-12-01 & 425\\
LeanHardware & \texttt{e739e2a03e94} & 2026-12-04 & v4.29.0 & 164\\
LNSym & \texttt{9dbef107d4ff} & 2026-11-28 & v4.35.0 & 164\\
PacSat (K--S) & \texttt{Zenodo 24584511} & -- & v4.31.0 & 1,217\\
ruby-lean & \texttt{9880db4269c2} & 2026-10-13 & v4.34.1 & 1,015\\
sail-riscv-lean & \texttt{51c635c46012} & 2026-08-20 & v4.29.0 & 1,257\\
Sparkle & \texttt{6b71f38ac6ee} & 2026-12-05 & v4.36.0 & 323\\
systolic-abft & \texttt{e0526e607cfc} & 2026-11-23 & v4.35.0 & 9\\
Wavelet & \texttt{9ef3a89aa6b2} & 2026-06-14 & v4.24.0 & 656\\
\bottomrule
\end{tabular}

\end{table}

{\small\begin{longtable}{@{}p{2.2cm}p{4.4cm}p{4.6cm}p{1.6cm}@{}}
\caption{Model connection and trust profile of each audited project (\cref{sec:levels}).}\label{tab:levels}\\
\toprule Project & Model connection & Unverified boundary & Profile\\ \midrule\endfirsthead
\toprule Project & Model connection & Unverified boundary & Profile\\ \midrule\endhead
\bottomrule\endfoot
HDLean & Lean-native designs; emitters partly proved (round trips) & Final printing to text and downstream tools (Yosys etc.) & C3/T\\
LambdaHDL & Lean-native designs; emitters not proved (README trust model) & SV/FIRRTL/C++/SMT emitters (validated by difftest and LEC) & C3/T\\
ruby-lean & Lean-native definitions & Any extraction to hardware & C3/M\\
Wavelet & Lean-native IR semantics & Rust-DSL frontend and CIRCT/CGRA backends outside the verified core & C3/T\\
Graphiti & Lean-native graph semantics; graphs imported from Dynamatic & Graph import/export and the Dynamatic toolchain & C3/T\\
Lean-MLIR & Lean-embedded MLIR semantics & MLIR parsing macros; generated LLVM tests use debug.skipKernelTC (not built by CI) & C3/T\\
LNSym & Hand-written Arm ISA model (validated by cosimulation) & ISA model fidelity; binary extraction & C2--C3/M\\
Sparkle & Lean-embedded designs; verilog! macro parses Verilog into Lean models & SV emitter and verilog! parser unverified; assert theorems emitted as sorry & C0--C3/T\\
sail-riscv-lean & Generated by an unverified Sail-to-Lean translator & Sail-to-Lean translation; 75 uninterpreted primitives declared as axioms & --/T (model)\\
systolic-abft-checker & Lean model of the checker arithmetic & RTL verified separately (SymbiYosys) and not linked & C3/M\\
PacSat (Kaufmann-Saccomani) & Theorem stated about the AIGER file bytes via a Lean parser & Lean compiler/interpreter for native\_decide on a proved-sound checker & C2/A\\
LeanHardware & RTL imported via Yosys and a Python importer into LeanRTL (frozen AST checked by text match) & Yosys lowering and Python importer; native execution of Lean checker/topology definitions (C2) & C2--C3/T\\
\end{longtable}
}

\Cref{tab:headlines} lists the headline results behind each profile.

{\small\begin{longtable}{@{}p{2.5cm}>{\raggedright\arraybackslash}p{8.0cm}l l@{}}
\caption{Headline manifest. Only results presented as complete contribute to Profile; the Sparkle assertion that an example advertises as proved is included although it is admitted with \sorry. The in-progress LNSym result is shown for scope and excluded. Boundary suffixes follow project context.}\label{tab:headlines}\\
\toprule Project & Selected theorem or result & Status & Class\\ \midrule\endfirsthead
\toprule Project & Selected theorem or result & Status & Class\\ \midrule\endhead
\bottomrule\endfoot
Graphiti & Graphiti.\allowbreak JoinComm.\allowbreak refines / verified\_\allowbreak rewrite & complete & C3\\
Graphiti & Graphiti.\allowbreak LoopRewrite.\allowbreak refines & complete & C3\\
Graphiti & Graphiti.\allowbreak run\textquotesingle{}\_\allowbreak refines & complete & C3\\
HDLean & HDLean.\allowbreak Counter.\allowbreak Challenge.\allowbreak correctness & complete & C3\\
HDLean & HDLean.\allowbreak Fifo.\allowbreak Challenge.\allowbreak correctness & complete & C3\\
LambdaHDL & LambdaHDL.\allowbreak DesignOpt.\allowbreak runDesign\_\allowbreak opt\_\allowbreak eq & complete & C3\\
LambdaHDL & LambdaHDL.\allowbreak DCE.\allowbreak stepModule\_\allowbreak dce\_\allowbreak eq & complete & C3\\
Lean-MLIR & denote\_\allowbreak rewritePeepholeAt & complete & C3\\
Lean-MLIR & AlivePaperExamples.\allowbreak shift\_\allowbreak mul; bitvec\_\allowbreak AddSub\_\allowbreak 1309 & complete & C3\\
LeanHardware & CaseCPU.\allowbreak Bridge.\allowbreak rtl\_\allowbreak isa\_\allowbreak refinement & complete & C2\\
LeanHardware & CaseCPU.\allowbreak Bridge.\allowbreak rtl\_\allowbreak cycle\_\allowbreak refinement & complete & C2\\
LeanHardware & CaseCPU.\allowbreak drained\_\allowbreak refinement & complete & C3\\
LNSym & SHA512.\allowbreak sha512\_\allowbreak block\_\allowbreak armv8\_\allowbreak loop\_\allowbreak 1 & complete & C3\\
LNSym & GCMGmultV8Program.\allowbreak gcm\_\allowbreak gmult\_\allowbreak v8\_\allowbreak program\_\allowbreak run\_\allowbreak 27 & in progress & C0\\
LNSym & Abs.\allowbreak correct & complete & C2\\
PacSat (K--S) & Amulet.\allowbreak is\_\allowbreak multiplier (examples/sp\_\allowbreak ar\_\allowbreak cl\_\allowbreak 4) & complete & C2\\
ruby-lean & Ruby.\allowbreak Sorter.\allowbreak bitonicSorter\_\allowbreak sorts & complete & C3\\
ruby-lean & Ruby.\allowbreak Sorter.\allowbreak bitonicSorter\_\allowbreak pipelined & complete & C3\\
sail-riscv-lean & No headline proof (generated ISA model) & model & --\\
Sparkle & delay8.\allowbreak ved\_\allowbreak u1 (\#ved\_\allowbreak u1, U1Stmt) & complete & C3\\
Sparkle & Sparkle.\allowbreak Verification.\allowbreak CounterProps.\allowbreak counter\_\allowbreak counts\_\allowbreak correctly & complete & C3\\
Sparkle & counter8\_\allowbreak en.\allowbreak Verify.\allowbreak auto\_\allowbreak assert\_\allowbreak 0 & advertised as proved & C0\\
systolic-abft & Abft.\allowbreak single\_\allowbreak error\_\allowbreak located & complete & C3\\
systolic-abft & Abft.\allowbreak no\_\allowbreak false\_\allowbreak alarm\_\allowbreak col / no\_\allowbreak false\_\allowbreak alarm\_\allowbreak row & complete & C3\\
Wavelet & Wavelet.\allowbreak Compile.\allowbreak sim\_\allowbreak compile\_\allowbreak fn & complete & C3\\
Wavelet & Wavelet.\allowbreak compile\_\allowbreak forward\_\allowbreak sim & complete & C3\\
\end{longtable}
}

\section{Audit Details}\label{app:audit}

\paragraph{Closures.}
For each project we generate a Lean file that imports all built modules and computes, memoized, the transitive axiom closure of every non-internal theorem over the constants in its type and value. This is what \pa computes, for tens of thousands of theorems in one pass. We cross-checked every 25th theorem declaration against Lean's \lean{collectAxioms}, sampling before compiler-generated lemmas are removed: \nCrossChecks checks, \nMismatch mismatches. The counts then exclude equation, injectivity, \lean{sizeOf} and other compiler-generated lemmas (\nGenerated of \nAudited declarations).
Older toolchains record native evaluation through the single axiom \lean{Lean.ofReduceBool}; from v4.29 each use adds an auxiliary axiom named \lean{\ldots.\_native.\allowbreak native\_decide.\allowbreak ax\_$i$} or \lean{\ldots.\_native.\allowbreak bv\_decide.\allowbreak ax\_$i$}. A marker on \lean{Std.Tactic.BVDecide} separates the two cases on older toolchains. For natively evaluated theorems we recompute the closure of each auxiliary axiom alone, which is the code actually compiled and run.

\paragraph{Source scan.}
A comment- and string-aware scan counts constructs that closures cannot see: \lean{debug.\allowbreak skipKernelTC}, declared axioms, \lean{@[extern]} and \lean{@[implemented\_by]}, unsafe declarations and unbounded heartbeats. Indirect bypasses are covered by replay, not this lexical scan. In Lean-MLIR's generated InstCombine tests the kernel switch occurs 9{,}076 times in 732 files (the 367 test files of Finding~1 and 365 of their proof files), none of them built at the audited commit.

\paragraph{Kernel replay.}
We replayed every counted module: \nReplayModules module/toolchain pairs, covering all \nReplayTheorems counted theorems, with no kernel rejection. Three groups needed extra work, none of it a proof problem: LeanHardware's case study is compiled by scripts outside Lake, so we used the audit's search paths; PacSat's standalone example and the systolic checker have no Lake build, so we compiled unchanged copies; and Sparkle's sidecar package had been built against a newer toolchain's library, so we rebuilt it in isolation with its own toolchain. We invoke the pinned checker's exact-module replay entry point; for the nightly and v4.24 toolchains without it, adapters submit declarations to the pinned kernel, preserving native-evaluation trust. Each path accepts a valid example and rejects a deliberately bypassed proof of \lean{False} with a kernel type mismatch. Replay checks stored declarations, including those beyond the filtered theorem census, but does not remove explicit or native axioms.

\paragraph{Other axiom tests.}
\begin{sloppypar}
Lean-MLIR's other two axiom-dependent tests are \lean{TestsSingleWidth.\allowbreak check\_\allowbreak axioms\_\allowbreak presburger}, using \lean{hashMap\_missing}, and \lean{WidthGeneralize.Tactic.\allowbreak test\_bv\_generalize\_\allowbreak simple\_spec}, using \lean{specializeAxiom}. Together with the 16 dependents of \lean{AxBoundedModelCheck} (Finding~3), these explain its 18; both additional axioms can inhabit any proposition or \lean{Sort}. Graphiti's two axiom-dependent theorems, \lean{ExprLow.\allowbreak build\_module\_\allowbreak interface\textquotesingle\_unique} and a companion lemma, use \lean{AssocList.\allowbreak bijectivePortRenaming\_\allowbreak inverse}, an axiom in its core library; neither is a headline result. sail-riscv-lean's 75 axioms, all in one file of ISA extras, declare functions into bit-vector, Boolean or Sail-monad types (floating-point operations and platform hooks); none states a proposition, and all these types are inhabited, so they underspecify the model without making anything provable. Its one counted theorem, \lean{Register.\allowbreak ofNat\_\allowbreak ctorIdx}, depends on no axiom at all.
\end{sloppypar}

\paragraph{Practical obstacles.}
Some module pairs cannot be imported together because both define the same auxiliary constant (Graphiti, LeanHardware); we split them into separate batches. Some headline proofs are compiled outside Lake by scripts (LeanHardware's case study); we reproduced their search paths. Sparkle's proof package pins a different toolchain from its parent and shares its build directory, so building one invalidates the other. Lean-MLIR's Hacker's Delight files are \emph{statement templates} closed with \sorry by design, whose open goals CI counts; a raw \sorry count without context can mislead. Our servers' C library is too old for the bundled compiler of recent toolchains, so we supplied a system compiler and CaDiCaL~3.1.0 without changing any project source.

\paragraph{Vacuity checks.}
For each project except the Sail model we chose one to three headline theorems from its README or paper, and checked (a) that all hypotheses can hold together, ideally by a Lean witness against the built project, (b) that the conclusion does not follow without the real argument, and (c) that the specification is not defined as the implementation. All checks run read-only against the projects' builds; scripts and logs are in our artifact.

\section{Tool}\label{app:tool}
\lean{lean-trust-audit} is a dependency-free Python package that runs on an already built Lake project; it never rebuilds the project or contacts the network. It has four commands: \lean{audit} writes a per-theorem table, a JSON summary and a Markdown report; \lean{replay} replays modules through the kernel with \lean{leanchecker}, or with a bundled adapter after a self-test in which it must accept a good fixture and reject a deliberately bad one; \lean{statement} drafts the Trust Statement of \cref{sec:recommendations}; and \lean{ci} fails a build when a theorem is in a rejected class (by default C0, i.e.\ any \sorry, proposition axiom or kernel bypass), optionally requiring a passing replay. Any error, including a disagreement with Lean's \lean{collectAxioms}, stops the tool. The boundary (M/T/A) is a judgment the author supplies; the tool never infers it.

Our research version of the audit produced \cref{tab:audit}. The systolic-array checker has no Lake build, so we compiled it with its pinned toolchain.

We then ran the released package on all twelve projects and compared its output with our audit theorem by theorem. Its counts match every column of \cref{tab:audit}, and it gives the same class to every theorem but one: a Lean-MLIR theorem that reaches the override \lean{Com.rec\textquotesingle}. The package keeps such a theorem in C1 until the user asserts that the override is proved equal to its specification (\lean{-{}-proved-override}). With that assertion, which matches our review, it agrees on every theorem. Its axiom lists also agree everywhere except PacSat's standalone example, where our archived record names the native-evaluation axiom differently; the class is the same. Running it on the whole corpus exposed two bugs, which we fixed: older native-evaluation proofs in Lean-MLIR were not traced, and the constructor-index helper that Lean generates for every inductive type was reported as a project override in 13 Sparkle theorems.

The package also checks its own axiom closure against Lean's \lean{collectAxioms}. Within each batch of imported modules it checks every 25th theorem, counting before compiler-generated lemmas are removed. The 1{,}129 checks over the corpus found no mismatch. Project by project they match the research audit's \nCrossChecks (\cref{app:audit}), plus two in the systolic-array checker, which the research audit compiled separately without this cross-check. The rejection paths run on real data: \sorry in four projects, proposition and arbitrary-type axioms, and Sparkle's \sorry-emitting macro, which \lean{ci} rejects. No audited project skips kernel checking, so that path is exercised only by the test suite, which covers every class, both replay back ends and the CI policy.

\section{Cost Study Setup}\label{app:setup}

\paragraph{In-Lean theorems.}
For equivalence checking we generate, for each design pair, a Lean file that embeds the bytes of both AIGER files and proves that for all inputs every output of the original equals the corresponding output of the optimized circuit. The proof is PacSat's \lean{circuits\_agree}, whose last step is \bvd's verified LRAT checker. For EPFL, all SAT tiers use the identical two-copy miter CNF, produced by our unverified Python encoding; the external and in-Lean checks use the same LRAT proof. The Lean theorem also checks the link from parsed circuit bytes to that encoding. Multiplier modes need not produce identical certificates. Each file also proves that both circuits parsed to the expected size, since a failed parse would make the theorem vacuous, and a deliberately truncated proof is rejected. For multipliers we use the PacSat flow unchanged.

\paragraph{Multiplier family.}
The AOKI suite contains the simple-partial-product, array, ripple-carry architecture only at widths 4 and 64, so we generate it for $n\in\{4,6,8,10,12,14,16,20,24,32,48,64\}$ with a short script. Every generated netlist is verified by AMulet2 and by the PacSat theorem itself, whose specification is \lean{a * b}; up to width~10, ABC and the SAT route also prove it equivalent to Yosys's synthesis of \lean{a * b}. The SAT route compares each generated multiplier with Yosys's ABC-optimized netlist of the same function, an independently synthesized implementation. The SAT sweep solved 4 of 9 attempted widths (12 planned). CaDiCaL and Kissat stopped after both timed out at width 12; ABC continued until it had timed out at five consecutive widths.

\paragraph{Measurement.}
We used two shared servers with identical CPUs (AMD EPYC 7662, 64 cores, 503\,GiB), host B with simultaneous multithreading and host A without, and report single-threaded CPU time (user + system) and peak resident memory. All tiers of an instance ran on the same server. The EPFL and AOKI tables and the algebraic sweep use host A, with the median of three runs; the largest EPFL design, the designs that do not finish, the SAT sweep and the probes ran once on host B, which was 1.3--1.6$\times$ slower for CaDiCaL. Limits were 1\,h elapsed per external step and 2\,h per Lean check; reported times are CPU times. Lean times include loading PacSat and its Mathlib dependencies, whose import-only median in separate runs is \baseLnxSeven\,s on host A (range 3.40--4.07\,s) and \baseLnxTen\,s on host B. These controls are references, not lower bounds: a tiny design's full-check median can be lower across separate runs. Repeated runs of 14 EPFL pairs and 4 multipliers varied by a median of \varCVmedian\% and at most \varCVmax\%.

\section{Landscape}\label{app:taxonomy}
\paragraph{Search protocol and queries.}
The cutoff and search execution date were 7 December 2026. We searched arXiv abstracts (including the date-ordered query \texttt{Lean 4 hardware}), DBLP titles, Scholar-style web results, GitHub READMEs and Reservoir, then checked included entries against primary sources. Papers, preprints and repositories of the same development were merged. Eligible works supply hardware semantics or proofs in Lean~4 during 2023--2026; plans, Lean~3 work, other assistants, and software-only clients of existing ISA models were excluded. This is a targeted bibliography search, not a systematic review; the artifact retains the full discovery and exclusion logs. The representative literal discovery queries recorded in that log are:
\begin{itemize}\raggedright
\item "Lean 4" hardware verification circuit arxiv -site:\allowbreak github.com -site:\allowbreak youtube.com
\item "Lean 4" hardware verification arxiv SAT checker LRAT circuit 2024 2025
\item "Lean 4" hardware verification arxiv -site:\allowbreak youtube.com -site:\allowbreak reddit.com
\item "Lean 4" hardware verification Sparkle Graphiti Wavelet
\item "Lean 4" (hardware OR RTL OR Verilog OR FPGA OR Chisel OR CIRCT) verification -site:\allowbreak youtube.com -site:\allowbreak reddit.com
\item "Lean 4" (processor OR ISA OR "RISC-V" OR Arm OR "memory model" OR "cache coherence") verification arxiv
\item "Lean 4" (multiplier OR "floating point" OR systolic OR accelerator) verification
\item "Lean 4" "LRAT" "certified" paper
\item "Lean" "width-independent" "2025"
\item "Lean" hardware "security" masking "Barrett" Iskander Kirah arxiv
\item "Lean" "Jolt" "2026/2157"
\item Lean hardware verification systolic abft checker github
\item "Let It Flow" "Lean" Wavelet
\item "Lean-MLIR" ITP 2024
\item "Lean" "memory" "heterogeneous" PLDI 2026
\end{itemize}
Named searches additionally covered MLIR, Wavelet, masking and Jolt; DBLP queries used exact titles or author/tool pairs for the included works and background tools. The arXiv hardware query was sorted by announcement date. DBLP anti-bot responses and inaccessible primary repositories were not treated as evidence.

\begin{table}[h]
\centering\small
\caption{Retrieval limits for the four LLM-assisted front-end works. Absence means no repository was retrieved, not a failed build.}
\begin{tabular}{@{}l l@{}}\toprule
Work & Audit selection\\\midrule
LeanHardware/LeanRTL & Public repository built and audited\\
CircuitProver & No public repository retrieved\\
QiMeng-TheoremV & No public repository retrieved\\
Rtl2lean & No public repository retrieved\\\bottomrule
\end{tabular}
\end{table}

{\small\begin{longtable}{@{}>{\raggedright\arraybackslash}p{3.4cm}>{\raggedright\arraybackslash}p{2.1cm}>{\raggedright\arraybackslash}p{1.8cm}>{\raggedright\arraybackslash}p{2.0cm}>{\raggedright\arraybackslash}p{4.8cm}@{}}
\caption{All works of the landscape (\cref{sec:landscape}). $^\dagger$ audited; $^\ast$ LLM/agent workflow documented.}\label{tab:taxfull}\\
\toprule Work & Venue / status & Layer & Trust surface & Summary\\ \midrule\endfirsthead
\toprule Work & Venue / status & Layer & Trust surface & Summary\\ \midrule\endhead
\bottomrule\endfoot
FloatLib\newline\citep{george2026floatlib} & arXiv preprint & Gate \& arithmetic & Kernel-only & Formalizes encoded floating-point formats, certified arithmetic backends, and mathematical rounding guarantees.\\
FloatSpec\newline\citep{beneficialaifoundation2026floatspec} & Documented repository & Gate \& arithmetic & Kernel-only & Ports floating-point format, rounding, and IEEE encoding specifications into Lean.\\
systolic-abft-checker$^\dagger$\newline\citep{amarelyy2026systolic} & Documented repository & Gate \& arithmetic & Kernel-only & Proves checksum-checker arithmetic used in a fault-tolerant systolic accelerator.\\
ARCH HDL floating point\newline\citep{zhao2026floating} & arXiv preprint & Gate \& arithmetic & Unverified front end & Proves rounding correctness of multiplier-bearing floating-point operators rendered from a shared compiler IR.\\
bv\_decide/\allowbreak LeanSAT\newline\citep{boving2025bitvector} & OOPSLA 2025 & Gate \& arithmetic & Verified checker & Provides verified bitblasting, AIG/CNF translation, and LRAT checking for Lean bitvector goals.\\
Kaufmann--Saccomani PacSat$^\dagger$\newline\citep{kaufmann2026composing} & arXiv preprint & Gate \& arithmetic & Verified checker & Composes algebraic and SAT certificates into a theorem about input multiplier circuits.\\
Width-independent bitvectors\newline\citep{bhat2025width} & OOPSLA 2025 & Gate \& arithmetic & Verified checker & Provides certified automation for bitvector predicates quantified over bit widths.\\
CktFormalizer/\allowbreak CktLean$^\ast$\newline\citep{xiong2026cktformalizer} & arXiv preprint & RTL \& HDLs & Kernel-only & Generates circuits in a typed Lean HDL and proves source-level equivalence for selected designs.\\
HDLean$^\dagger$\newline\citep{nathsou2026hdlean} & Documented repository & RTL \& HDLs & Kernel-only & Provides executable hardware semantics, refinement proofs, bitblasting, and proved printer/parser round trips.\\
LambdaHDL$^\dagger$$^\ast$\newline\citep{lambdaclass2026lambda} & Documented repository & RTL \& HDLs & Kernel-only & Verifies selected compiler passes for a guarded-rule HDL with several hardware backends.\\
ruby-lean$^\dagger$\newline\citep{satnam2026ruby} & Documented repository & RTL \& HDLs & Kernel-only & Verifies parameterized sorting networks, pipelines, and relative FPGA layouts using structural circuit semantics.\\
Sparkle$^\dagger$\newline\citep{hashimoto2026sparkle} & Documented repository & RTL \& HDLs & Kernel-only & Embeds hardware in Lean and offers kernel-checked source-to-IR proofs for supported circuit shapes.\\
CircuitProver$^\ast$\newline\citep{yang2026circuitprover} & arXiv preprint & RTL \& HDLs & Unverified front end & Constructs reusable proofs for parameterized hardware translated into Lean.\\
LeanHardware/\allowbreak LeanRTL$^\dagger$$^\ast$\newline\citep{fang2026leanhardware} & arXiv preprint & RTL \& HDLs & Unverified front end & Clarifies specifications and proves refinement of Lean models imported from generated Verilog.\\
QiMeng-TheoremV$^\ast$\newline\citep{cao2026qimeng} & arXiv preprint & RTL \& HDLs & Unverified front end & Agents prove equivalence between translated RTL models and higher-level specifications.\\
Rtl2lean$^\ast$\newline\citep{lyu2026rtl} & arXiv preprint & RTL \& HDLs & Unverified front end & Translates SystemVerilog and builds reusable hierarchical Lean theorem libraries.\\
Graphiti$^\dagger$\newline\citep{herklotz2026graphiti} & ASPLOS 2026 & Compilers \& IRs & Kernel-only & Proves dataflow graph rewrites enabling out-of-order hardware execution.\\
Lean-MLIR$^\dagger$\newline\citep{bhat2024peephole} & ITP 2024 & Compilers \& IRs & Kernel-only & Defines SSA semantics and proves peephole rewrite preservation, including hardware-oriented compiler representations.\\
Verified RISC-V instruction selection\newline\citep{salinhkuhn2026selection} & Archived thesis prototype & Compilers \& IRs & Kernel-only & Refines LLVM operations into RISC-V instructions through proved rewrites in a shared dialect.\\
Wavelet$^\dagger$\newline\citep{lin2026flow} & arXiv preprint & Compilers \& IRs & Kernel-only & Proves simulation and determinacy for two core asynchronous-dataflow compiler passes.\\
Composable MSI coherence\newline\citep{camaioni2026composable} & CPP 2026 & ISA \& memory & Kernel-only & Proves MSI coherence compositionally through separate MI/SI protocols and local invariants.\\
Formalizing PTX$^\ast$\newline\citep{koska2026ptx} & arXiv preprint & ISA \& memory & Kernel-only & Defines PTX execution and memory semantics to prove partial correctness of GPU kernels.\\
Heterogeneous coherence\newline\citep{zhang2026coherence} & PLDI 2026 & ISA \& memory & Kernel-only & Proves a compositional sufficient condition for heterogeneous cache protocols to implement compound memory consistency.\\
Salt application-to-silicon$^\ast$\newline\citep{hickey2026authority} & arXiv preprint & ISA \& memory & Kernel-only & Reports an AI-built verified software stack and RISC-V processor with separately checked silicon-boundary equivalence.\\
sail-riscv-lean$^\dagger$\newline\citep{opencompl2026riscv} & Documented repository & ISA \& memory & Unverified front end & Imports the official Sail RISC-V specification into Lean as an ISA model.\\
LNSym$^\dagger$\newline\citep{leanprover2026lnsym} & Documented repository & ISA \& memory & Verified checker & Models Armv8 machine code and supplies symbolic simulation for cryptographic routine proofs.\\
Barrett one-bit barrier\newline\citep{iskander2026barrett} & arXiv preprint & Security \& ZK & Kernel-only & Bounds masked Barrett preimage multiplicity and exhibits tight leakage witnesses.\\
Fresh masking composition\newline\citep{iskander2026fresh} & arXiv preprint & Security \& ZK & Kernel-only & Proves fresh-mask butterfly uniformity and pipeline composition over arbitrary positive moduli.\\
PQC ring foundations\newline\citep{iskander2026ring} & arXiv preprint & Security \& ZK & Kernel-only & Proves universal independence and masking results over modular rings.\\
Prime-Field PINI\newline\citep{iskander2026prime} & arXiv preprint & Security \& ZK & Kernel-only & Proves compositional arithmetic masking security under fresh randomness between pipeline stages.\\
Jolt-QED\newline\citep{biswas2026jolt} & arXiv preprint & Security \& ZK & Unverified front end & Proves Jolt instruction expansions implement corresponding instructions in a Sail-derived RISC-V model.\\
SP1/\allowbreak Clean\newline\citep{succinctlabs2026spone} & Documented repository & Security \& ZK & Unverified front end & Proves instruction-chip soundness against Sail semantics and tracks correspondence to Rust arithmetic constraints.\\
\end{longtable}
}

\clearpage
\section{Cost Study: Per-Instance Data}\label{app:cost}
{\scriptsize\begin{longtable}{@{}l r r r r r r r r r l@{}}
\caption{EPFL equivalence checks (original versus ABC-optimized), CPU seconds. \emph{Raw}: no certificate. \emph{+LRAT}: CaDiCaL writing the LRAT proof. \emph{cake\_lpr}, \emph{lrat-check}: external checking of that proof. \emph{Lean}: the theorem about both AIGER files, checked with the same proof (gross, including the import). \emph{L/ext}: (+LRAT + Lean)/(+LRAT + cake\_lpr), omitted when the denominator is below 1\,s. Per-instance ratios include designs with raw time below the 1\,s threshold (e.g.\ arbiter), so they differ from Finding~6\textquotesingle s $n=5$ median set. Last column: host, and the number of repetitions whose median is shown.}\label{tab:epfl}\\
\toprule Design & ANDs & Proof & ABC & CaDiCaL & +LRAT & cake & lrat- & Lean & L/ext & Host\\
 & & (MiB) & \multicolumn{2}{c}{raw} & & \_lpr & check & & & \\ \midrule\endfirsthead
\toprule Design & ANDs & Proof & ABC & CaDiCaL & +LRAT & cake & lrat- & Lean & L/ext & Host\\ \midrule\endhead
\bottomrule\endfoot
ctrl & 174 & 0.0 & 0.04 & 0.00 & 0.00 & 0.00 & 0.00 & 3.4 & -- & host A\,$\times$3\\
router & 257 & 0.0 & 0.03 & 0.00 & 0.00 & 0.00 & 0.00 & 3.5 & -- & host A\,$\times$3\\
int2float & 260 & 0.1 & 0.03 & 0.00 & 0.00 & 0.00 & 0.00 & 3.3 & -- & host A\,$\times$3\\
dec & 304 & 0.6 & 0.02 & 0.01 & 0.02 & 0.02 & 0.01 & 3.4 & -- & host A\,$\times$3\\
cavlc & 693 & 0.4 & 0.04 & 0.03 & 0.04 & 0.02 & 0.01 & 3.4 & -- & host A\,$\times$3\\
priority & 978 & 0.9 & 0.14 & 0.07 & 0.08 & 0.04 & 0.02 & 3.5 & -- & host A\,$\times$3\\
adder & 1{,}020 & 1.2 & 0.05 & 0.05 & 0.06 & 0.05 & 0.03 & 3.6 & -- & host A\,$\times$3\\
i2c & 1{,}342 & 0.4 & 0.07 & 0.05 & 0.05 & 0.02 & 0.01 & 3.6 & -- & host A\,$\times$3\\
max & 2{,}865 & 3.7 & 0.21 & 0.29 & 0.33 & 0.19 & 0.08 & 3.9 & -- & host A\,$\times$3\\
bar & 3{,}336 & 7.4 & 0.27 & 1.86 & 1.94 & 0.37 & 0.16 & 4.0 & 2.56 & host A\,$\times$3\\
sin & 5{,}416 & -- & 1.79 & TO & \multicolumn{5}{c}{timeout} & host B\\
arbiter & 11{,}839 & 7.4 & 0.04 & 0.40 & 0.51 & 0.49 & 0.18 & 5.2 & 5.68 & host A\,$\times$3\\
voter & 13{,}758 & 51.5 & 1.99 & 5.97 & 6.38 & 2.56 & 1.00 & 7.0 & 1.49 & host A\,$\times$3\\
square & 18{,}484 & 16{,}953.4 & 11.05 & 1{,}352.23 & 1{,}312.70 & 1{,}090.00 & 312.21 & 2{,}271.6 & 1.49 & host B\\
sqrt & 24{,}618 & -- & 3.49 & TO & \multicolumn{5}{c}{timeout} & host B\\
multiplier & 27{,}062 & 5{,}112.9 & 2.63 & 600.58 & 640.16 & 281.45 & 88.16 & 444.1 & 1.18 & host A\,$\times$3\\
log2 & 32{,}060 & -- & 14.78 & TO & \multicolumn{5}{c}{timeout} & host B\\
mem\_ctrl & 46{,}836 & 126.1 & 5.33 & 34.18 & 38.58 & 6.74 & 2.51 & 16.9 & 1.22 & host A\,$\times$3\\
div & 57{,}247 & -- & 6.69 & TO & \multicolumn{5}{c}{timeout} & host B\\
hyp & 214{,}335 & -- & 29.34 & TO & \multicolumn{5}{c}{timeout} & host B\\
\end{longtable}
}
{\scriptsize\begin{longtable}{@{}l r r r r r r r r r@{}}
\caption{The 64-bit AOKI multipliers of the PacSat selection, CPU seconds, host A. \emph{ext.}: AMulet2 adder substitution with its LRAT checked by \lean{cake\_lpr}, plus PAC proof generation and Pacheck2; \emph{ext.\ chk.}: the checking part of it (Pacheck2 + \lean{cake\_lpr}). \emph{gen.}: AMulet2 writing the Lean file. \emph{Lean}: checking that file (gross, including the library load of about 3.5\,s). \emph{L/ext}: (gen.\ + Lean)/ext., omitted when the denominator is below 1\,s.}\label{tab:aoki}\\
\toprule Design & ANDs & AMulet2 & ext. & ext. & PAC & gen. & Lean file & Lean & L/ext\\
 & & verify & total & chk. & (MiB) & & (MiB) & & \\ \midrule\endfirsthead
\toprule Design & ANDs & AMulet2 & ext. & ext. chk. & PAC & gen. & Lean file & Lean & L/ext\\ \midrule\endhead
\bottomrule\endfoot
bp-ar-cs & 39{,}127 & 0.61 & 1.24 & 0.50 & 6.9 & 0.88 & 9.8 & 15.0 & 12.8\\
bp-ba-csf & 38{,}024 & 1.50 & 2.21 & 0.54 & 6.0 & 1.93 & 11.1 & 15.0 & 7.7\\
bp-bd-hc & 38{,}018 & 1.18 & 1.70 & 0.66 & 5.8 & 1.07 & 13.7 & 14.8 & 9.4\\
bp-cn-lf & 36{,}252 & 7.50 & 15.73 & 8.15 & 55.2 & 8.34 & 60.5 & 247.4 & 16.3\\
bp-ct-rc & 32{,}951 & 0.37 & 0.91 & 0.41 & 5.5 & 0.63 & 8.0 & 13.1 & --\\
bp-dt-cn & 38{,}362 & 0.57 & 1.27 & 0.53 & 7.9 & 0.85 & 10.7 & 16.6 & 13.8\\
bp-os-cl & 58{,}759 & 8.30 & 12.98 & 4.86 & 5.8 & 7.38 & 90.8 & 22.2 & 2.3\\
bp-wt-rb & 37{,}768 & 0.68 & 1.30 & 0.52 & 5.8 & 0.94 & 11.5 & 14.9 & 12.2\\
sp-ar-bk & 48{,}045 & 0.31 & 0.94 & 0.48 & 7.0 & 0.71 & 11.5 & 16.7 & --\\
sp-ba-cl & 74{,}263 & 10.83 & 18.15 & 6.21 & 9.2 & 7.23 & 81.1 & 25.4 & 1.8\\
sp-bd-csv & 49{,}017 & 1.44 & 2.22 & 0.65 & 7.7 & 1.78 & 13.3 & 17.4 & 8.6\\
sp-cn-ks & 48{,}876 & 6.40 & 10.98 & 4.54 & 47.3 & 6.41 & 66.6 & 133.5 & 12.7\\
sp-ct-rb & 41{,}712 & 0.48 & 1.22 & 0.51 & 5.2 & 0.83 & 11.4 & 14.0 & 12.2\\
sp-dt-bc & 48{,}189 & 0.64 & 1.94 & 0.97 & 12.4 & 1.18 & 19.2 & 23.3 & 12.6\\
sp-os-rc & 49{,}392 & 0.43 & 1.15 & 0.55 & 8.0 & 0.74 & 11.4 & 16.8 & 15.3\\
sp-wt-lf & 49{,}889 & 0.90 & 1.73 & 0.81 & 9.4 & 1.19 & 16.8 & 20.3 & 12.4\\
\end{longtable}
}

\end{document}